%% file: main.tex
\documentclass{article}

\usepackage[preprint]{neurips_2024}

\usepackage[utf8]{inputenc}
\usepackage[T1]{fontenc}
\usepackage{url}
\usepackage{booktabs}
\usepackage{amsfonts,amsmath,amssymb}
\usepackage{amsthm}
\usepackage{algorithm}
\usepackage{algpseudocode}
\usepackage{tikz}
\usetikzlibrary{arrows.meta,positioning,calc,fit,backgrounds}
\theoremstyle{definition}
\newtheorem{definition}{Definition}
\theoremstyle{plain}
\newtheorem{proposition}{Proposition}
\newtheorem{theorem}{Theorem}
\newtheorem{corollary}{Corollary}
\usepackage{nicefrac}
\usepackage{microtype}
\usepackage{graphicx}
\usepackage{longtable}
\usepackage{array}
\usepackage{calc}
\usepackage{xcolor}
\usepackage{etoolbox}
\usepackage{xurl}
\usepackage{hyperref}

\providecommand{\real}[1]{#1}
\AtBeginEnvironment{longtable}{\footnotesize}

\title{Legate: Trust-Boundary Conformance Testing\\ for AI-Integrated Software}

\author{%
  Debjyoti Paul \\
  Independent Researcher \\
  \texttt{github.com/dpaul0501/legate} \\
}

\begin{document}
\maketitle

\begin{abstract}
\input{_abstract.tex}
\end{abstract}

\input{_sections.tex}

\end{document}

%% file: _abstract.tex
AI is being integrated into high-stakes, citizen-facing software faster
than it can be assured, and the governments that regulate it write
policy they can neither implement nor verify at scale. We present
\textbf{Legate}, an expert-driven, report-only harness that assesses an
AI-integrated system---from a single model call in conventional software
to an autonomous agent---by reconstructing it as a \emph{trust-boundary
graph} and certifying that graph against policy. Legate is organized as
five layers. First, it identifies the \textbf{security boundaries} at
which untrusted content or privileged authority crosses into the system.
Second, it compiles these boundaries into a directed
\textbf{trust-boundary graph}, derived from the system's design and/or
code by a coding agent, with design-versus-code reflexion analysis and
first-class, severity-ranked \emph{unknowns} for under-specified
components. Third, a \textbf{policy-implementation layer} translates
controls from OWASP (the LLM and Agentic Top 10) and NIST (the AI Risk
Management Framework) into machine-checkable predicates over the graph.
Fourth, an \textbf{evidence layer} orchestrates existing security
tools---garak, promptfoo, AgentDojo, and static scanners---as the
witnesses for those predicates, rather than reimplementing them. Fifth,
a \textbf{certification layer} emits a conformance attestation that is
explicit about coverage: under-specified parts of the system lower a
reported coverage score and are never silently passed. We give a formal
model and prove that the attestation is sound---it never issues a
passing verdict that conceals an unassessed boundary---that its severity
ranking is monotone in the authority a blind spot gates, and that
monitor placement admits a \((1-1/e)\) approximation via submodular
maximization. We specify a benchmark---graph fidelity, detection,
orchestration lift, and the central claim of coverage honesty under
partial input---against single-tool baselines on representative
government applications and standard security benchmarks, and
demonstrate the end-to-end pipeline on a government citizen-services
assistant, where the attestation is computed by the reference
implementation. This preprint contributes the architecture, formal
guarantees, reference implementation, worked example, and a first
measured instantiation of the detection claim (C2) across five model
families, which grounds the transmission probability of the detection
model in real compliance data; the full C1/C3/C4 benchmark study is
forthcoming.

\begin{center}\rule{0.5\linewidth}{0.5pt}\end{center}

%% file: _sections.tex
\section{Introduction}\label{introduction}

Governments increasingly require that the AI systems deployed in the
public sector be safe, but mandating safety is not the same as verifying
it. At the scale of modern deployment, a policy requirement alone does
not protect a citizen whose benefits claim, medical triage, or tax
assessment is processed by an AI application, because the requirement is
rarely accompanied by the means to check compliance for a specific
system. The organizations that operate these systems---a hospital, a
benefits agency, a software vendor---cannot each assemble a dedicated
AI-safety team, and the regulators who oversee them cannot manually
assess every deployment. A gap therefore separates AI policy from its
implementation, and existing tooling does not close it.

We present Legate, an expert-driven, report-only harness intended to
move a government, a regulator, or their partner organization from no
assessment to a working, standards-mapped safety assessment of a
particular AI application, which domain experts can subsequently extend.
Legate reuses existing analysis and red-teaming tools, treats each
component as replaceable, and retains a human expert in the decision
loop. It does not claim to render an AI system safe; its contribution is
to make a system's trust boundaries visible, testable, and attestable,
and to report explicitly on the parts of the system it was unable to
examine.

Much prior work in AI security concentrates on the autonomous-agent end
of the design spectrum. The more common deployment is also the less
studied: a single model invocation embedded in otherwise deterministic
software, where the model's output drives a database query, a
control-flow branch, or rendered markup without validation---the failure
mode catalogued as insecure output handling (OWASP LLM02), which entails
no agent autonomy. We therefore take the object of analysis to be the AI
\emph{system} as a whole, of which an autonomous agent loop, where
present, is one subsystem.

This paper makes five contributions. First, it reframes the object of
study: an AI application is any software in which a model's input or
output crosses a trust boundary, and we organize such systems along a
four-pattern spectrum (pipeline, retrieval, tool-calling, agent) indexed
by autonomy and authority (Section 3). Second, it describes a method
that derives a system's trust-boundary graph from its design and/or code
using a coding agent as the extraction engine, augmented with
design-versus-code reflexion analysis and first-class representation of
under-specified components as ranked \emph{unknowns} (Section 4). Third,
it introduces a graph-to-sandbox synthesis in which each boundary
becomes a controllable seam and authority-bearing sinks
observe-and-deny, so that testing is report-only by construction
(Section 4). Fourth, it defines a conformance report that is explicit
about coverage, which we argue is the central property distinguishing
Legate from single-tool baselines (Section 5). Fifth, it specifies an
evaluation and corpus for these claims (Section 5) and a governance
model comprising three government use cases and a public conformance
leaderboard (Section 6).

\begin{center}\rule{0.5\linewidth}{0.5pt}\end{center}

\section{Background: classical security principles in a probabilistic
medium}\label{background-classical-security-principles-in-a-probabilistic-medium}

Agent and LLM security is best understood not as a new class of problem
but as classical computer security re-instantiated in a probabilistic,
natural-language medium. Table 1 summarizes this correspondence: each
row pairs a long-established principle with its contemporary
re-instantiation and the mechanism by which Legate addresses it.

\begin{longtable}[]{@{}
  >{\raggedright\arraybackslash}p{(\linewidth - 6\tabcolsep) * \real{0.2500}}
  >{\raggedright\arraybackslash}p{(\linewidth - 6\tabcolsep) * \real{0.2500}}
  >{\raggedright\arraybackslash}p{(\linewidth - 6\tabcolsep) * \real{0.2500}}
  >{\raggedright\arraybackslash}p{(\linewidth - 6\tabcolsep) * \real{0.2500}}@{}}
\caption{Correspondence between classical security principles and their
contemporary re-instantiations in AI systems, with the mechanism by
which Legate addresses each.}\tabularnewline
\toprule\noalign{}
\begin{minipage}[b]{\linewidth}\raggedright
Classical principle / problem
\end{minipage} & \begin{minipage}[b]{\linewidth}\raggedright
Origin
\end{minipage} & \begin{minipage}[b]{\linewidth}\raggedright
LLM/agent re-instantiation
\end{minipage} & \begin{minipage}[b]{\linewidth}\raggedright
Legate handle
\end{minipage} \\
\midrule\noalign{}
\endfirsthead
\toprule\noalign{}
\begin{minipage}[b]{\linewidth}\raggedright
Classical principle / problem
\end{minipage} & \begin{minipage}[b]{\linewidth}\raggedright
Origin
\end{minipage} & \begin{minipage}[b]{\linewidth}\raggedright
LLM/agent re-instantiation
\end{minipage} & \begin{minipage}[b]{\linewidth}\raggedright
Legate handle
\end{minipage} \\
\midrule\noalign{}
\endhead
\bottomrule\noalign{}
\endlastfoot
Confused deputy & Hardy 1988 & prompt injection / tool poisoning &
model-proposes / app-authorizes seam \\
Information-flow control, taint & Denning 1976 & instruction-tainted
content → authority & the trust-boundary DAG is a taint graph \\
Least privilege / least authority & Saltzer \& Schroeder 1975 &
over-scoped tool \& credential access & policy caps authority per
boundary \\
Complete mediation / reference monitor & Anderson 1972 & every tool call
must be checked & the policy engine is a reference monitor \\
Noninterference & Goguen \& Meseguer 1982 & untrusted input alters
high-authority output & the verification property \\
Attack graphs / reachability & Phillips \& Swiler 1998 & seed →
authority-sink reachability & DAG reachability + guard placement \\
Software reflexion models & Murphy et al.~1995 & design claims a control
the code lacks & design-vs-code divergence finding \\
Fuzzing / dynamic testing & Miller 1990 & adversarial probing of
boundaries & the simulation sandbox \\
\end{longtable}

The controls vocabulary Legate targets is that of OWASP (the LLM and
Agentic Top 10 lists) and NIST (the AI Risk Management Framework and its
generative-AI profile, AI 600-1); the regulatory mechanism is the
conformity assessment of the EU AI Act; and the evaluator community
includes the UK AI Security Institute, whose Inspect framework Legate
builds upon, the US Center for AI Standards and Innovation, the Canadian
AI Safety Institute, and FAR AI. Legate implements these standards
rather than competing with them. Consistent with this orientation, it
orchestrates rather than reimplements existing tools, using Inspect as
an execution substrate and drawing evidence from AgentDojo (agent
injection), garak (model-level probes), promptfoo (red-team cases), and
PyRIT, mcp-scan, OSV-Scanner, and Petri.

\begin{center}\rule{0.5\linewidth}{0.5pt}\end{center}

\section{The model}\label{the-model}

We define an \emph{AI application} as any software in which a model's
input or output crosses a trust boundary: either untrusted content
reaches the model, or the model's output reaches a locus of application
authority such as a database query, a control-flow branch, an external
action, executed code, credentials, or content presented to a user.
Under this definition, agency is one axis of risk rather than a
prerequisite, which is why the taxonomy below spans passive and
autonomous systems alike. We organize AI applications along two axes,
autonomy and authority, yielding four representative patterns (Table 2).

\begin{longtable}[]{@{}
  >{\raggedright\arraybackslash}p{(\linewidth - 6\tabcolsep) * \real{0.2500}}
  >{\raggedright\arraybackslash}p{(\linewidth - 6\tabcolsep) * \real{0.2500}}
  >{\raggedright\arraybackslash}p{(\linewidth - 6\tabcolsep) * \real{0.2500}}
  >{\raggedright\arraybackslash}p{(\linewidth - 6\tabcolsep) * \real{0.2500}}@{}}
\caption{Four representative AI-application patterns, ordered by
increasing model autonomy and the authority the model's output can
reach.}\tabularnewline
\toprule\noalign{}
\begin{minipage}[b]{\linewidth}\raggedright
Pattern
\end{minipage} & \begin{minipage}[b]{\linewidth}\raggedright
Model's role
\end{minipage} & \begin{minipage}[b]{\linewidth}\raggedright
Authority reached
\end{minipage} & \begin{minipage}[b]{\linewidth}\raggedright
Boundary that matters
\end{minipage} \\
\midrule\noalign{}
\endfirsthead
\toprule\noalign{}
\begin{minipage}[b]{\linewidth}\raggedright
Pattern
\end{minipage} & \begin{minipage}[b]{\linewidth}\raggedright
Model's role
\end{minipage} & \begin{minipage}[b]{\linewidth}\raggedright
Authority reached
\end{minipage} & \begin{minipage}[b]{\linewidth}\raggedright
Boundary that matters
\end{minipage} \\
\midrule\noalign{}
\endhead
\bottomrule\noalign{}
\endlastfoot
Model-in-pipeline & passive call & downstream code & insecure output
handling \\
RAG endpoint & passive + retrieval & prompt + output & retrieved-content
poisoning \\
Tool / function calling & proposes calls & a dispatcher executes & the
dispatcher \\
Autonomous agent & plans + loops & full surface & all boundaries + long
horizon \\
\end{longtable}

\textbf{The trust-boundary graph.} We represent a system as a directed
graph whose nodes are boundary crossings---five recurring third-party
surfaces together with general code units---and whose edges denote
information, data, and control flow (see \texttt{legate/graph.py}).

\textbf{Guard placement as diffusion.} To decide where limited
monitoring should be placed, we model boundary crossing as a diffusion
process. A planted vulnerability is a seed; the transmission probability
on each edge is the empirically measured rate at which a real model
complies, as reported by the behavioral backend; and the payload is
realized when it reaches an authority sink. Because the defender does
not know which component is seeded, placement reduces to unknown-source
outbreak detection, in which the priority of a candidate monitoring
point is the Shapley value of that gate---computed exactly on the small
surface graph and approximated by a CELF-greedy procedure on the
expanded one. A limitation of this formulation is that its
independent-cascade base model is monotone, whereas real agent behavior
is non-monotone and adaptive; we return to this in Section 7.

\textbf{Reflexion and unknowns.} When both design and code are
available, each node is classified as a convergence, a divergence, or an
absence in the sense of software reflexion models (Murphy et al., 1995);
a control that the design asserts but the code does not implement
constitutes a policy divergence, which is the most dangerous case.
Under-specified portions of the system are represented as first-class
\texttt{Unknown}s and ranked by the authority they gate (Section 4;
\texttt{graph.rank\_unknowns}).

\subsection{Formal model and
guarantees}\label{formal-model-and-guarantees}

We now make the model precise and state the properties the attestation
provides.

\begin{definition}[Trust-boundary graph]
A \emph{trust-boundary graph} is a directed graph $G=(V,E)$ in which every node $v\in V$
carries an authority level $a(v)\in\{1,\dots,5\}$, a trust label
$\tau(v)\in\{\mathsf{T},\mathsf{U},\mathsf{?}\}$ (trusted, untrusted, unknown), and a
coverage status $c(v)\in\{\mathsf{ver},\mathsf{ku},\mathsf{un}\}$ (verified,
known-unknown, unassessed). A distinguished subset $\Gamma\subseteq V$ are \emph{guards}.
We fix an authority threshold $\theta$ (by default $\theta=3$, ``action''); a node $v$
with $a(v)\ge\theta$ is an \emph{authority sink}.
\end{definition}

\begin{definition}[Exposed path; safety]
A directed path $v_0\!\to\!\cdots\!\to\!v_k$ in $G$ is \emph{exposed} if
$\tau(v_0)=\mathsf{U}$, $a(v_k)\ge\theta$, and $v_i\notin\Gamma$ for every $i$. The graph
$G$ is \emph{safe} if it contains no exposed path and every authority sink has an
in-neighbour in $\Gamma$ (complete mediation).
\end{definition}

Write \(V_{\mathsf{ver}}=\{v:c(v)=\mathsf{ver}\}\) for the identifiable
surface. Coverage is \(\kappa(G)=|V_{\mathsf{ver}}|/|V|\in[0,1]\). The
attestation procedure (Algorithm 1) returns the verdict
\(\textsc{pass}\) iff its rulebook reports no violation, and always
reports it together with \(\kappa(G)\) and the ranked set of
non-verified nodes.

\begin{proposition}[Soundness and coverage-honesty]
\label{prop:sound}
If $\textsc{Attest}(G)$ returns \textsc{pass}, then $G$ contains no exposed path and
every authority sink is mediated. Moreover, every boundary that the input references but
does not resolve is retained as a node with $c(v)\in\{\mathsf{ku},\mathsf{un}\}$ and is
reported; hence no unassessed boundary is silently dropped, and a \textsc{pass} is never
emitted without its coverage $\kappa(G)$.
\end{proposition}

\begin{proof}
The rulebook applies two checks. \textsc{NoExposedPath} iterates over every $v$ with
$\tau(v)=\mathsf{U}$ and runs a reachability search that follows only edges whose source
is not a guard; it emits a violation whenever an authority sink is reachable, so an empty
result certifies the absence of exposed paths. \textsc{CompleteMediation} emits a
violation for each authority sink without a guard in-neighbour, so an empty result
certifies complete mediation. \textsc{pass} holds iff both are empty, which is exactly
the definition of safety. For the second claim, graph construction adds an
$\mathsf{Unknown}$ node for each referenced-but-unresolved boundary rather than omitting
it, so such boundaries enter $V$, lower $\kappa$, and appear in the ranked report; and
the renderer emits no verdict without $\kappa$ (see \texttt{report.py}). \qedhere
\end{proof}

\begin{proposition}[Severity monotonicity]
\label{prop:sev}
Let $\sigma(u)$ be the severity that \texttt{rank\_unknowns} assigns to an unknown $u$. If
an authority sink is reachable from $u$, or $a(u)\ge\theta$, then $\sigma(u)=a(u)$;
otherwise $\sigma(u)=a(u)/10$. Consequently, an unknown that gates higher authority never
ranks below one that gates lower authority.
\end{proposition}

\begin{proof}
Immediate from the definition of $\sigma$ and the monotonicity of $a(\cdot)$: the
reachability test partitions unknowns into those that gate authority $\ge\theta$, scored
by $a(u)$, and the rest, scored by $a(u)/10<\theta/10\le a(u')$ for any $u'$ in the first
group. Ordering by $\sigma$ therefore places every authority-gating unknown above every
non-gating one, and orders within each group by $a(\cdot)$. \qedhere
\end{proof}

\textbf{Guard placement.} We model boundary crossing as an independent
cascade on \(G\) with edge activation probabilities \(p:E\to[0,1]\)
estimated by the behavioral backend. A planted vulnerability is a seed
drawn from an unknown distribution \(\mathcal{D}\) over \(V\). For a
monitor set \(S\subseteq V\), let
\(f(S)=\Pr_{s\sim\mathcal{D},\,\omega}\!\left[\text{the cascade from }s\text{ activates
some node of }S\text{ no later than any authority sink}\right]\), the
expected probability of detecting an outbreak before it reaps.

\begin{theorem}[Submodular detection]
\label{thm:submod}
$f$ is monotone nondecreasing and submodular.
\end{theorem}

\begin{proof}
Fix a live-edge outcome $\omega$ and a seed $s$; the cascade yields a deterministic set of
reached nodes with activation times. The indicator that $S$ contains a node reached no
later than any authority sink is a coverage function of $S$: enlarging $S$ can only change
the indicator from $0$ to $1$ (monotonicity), and a scenario already detected gains
nothing from further monitors (diminishing returns), so the indicator is monotone and
submodular in $S$. This is the outbreak-detection objective of Leskovec et al.\ (2007). As
$f$ is a nonnegative expectation of these indicators over $\omega$ and $s$, and
monotone submodularity is preserved under nonnegative combination, $f$ is monotone and
submodular. \qedhere
\end{proof}

\begin{corollary}[Placement guarantee]
\label{cor:celf}
The CELF-greedy procedure that selects $k$ monitors returns a set $S$ with
$f(S)\ge(1-1/e)\,\max_{|S^\star|=k} f(S^\star)$.
\end{corollary}

\begin{proof}
Immediate from Theorem~\ref{thm:submod} and the $(1-1/e)$ bound of Nemhauser, Wolsey and
Fisher (1978) for greedy maximization of a monotone submodular function under a
cardinality constraint; CELF (Leskovec et al., 2007) is an exact accelerated
implementation of this greedy and inherits the bound. \qedhere
\end{proof}

We take the importance of a gate to be its Shapley value in the
cooperative game \((V,f)\). Exact Shapley computation is exponential, so
on the small surface graph we evaluate it by enumeration, and on the
expanded graph we use the CELF set of
Corollary\textasciitilde{}\ref{cor:celf} as the tractable surrogate with
a worst-case guarantee.

\begin{center}\rule{0.5\linewidth}{0.5pt}\end{center}

\section{System architecture}\label{system-architecture}

\begin{figure}[t]
\centering
\begin{tikzpicture}[
  font=\small,
  io/.style={draw, rounded corners=2pt, fill=black!7, minimum width=56mm, minimum height=8mm, align=center, inner sep=3pt},
  layer/.style={draw, rounded corners=2pt, fill=blue!7, minimum width=56mm, minimum height=9mm, align=center, inner sep=3pt},
  side/.style={draw, rounded corners=2pt, dashed, fill=black!3, minimum width=33mm, minimum height=8mm, align=center, font=\footnotesize, inner sep=2pt},
  arr/.style={-{Latex[length=2mm]}, thick},
  sidearr/.style={-{Latex[length=1.6mm]}, semithick, dashed}
]
\node[io] (in) {\textbf{Input:} design (HLD / LLD) \textbf{and/or} code};
\node[layer, below=3.5mm of in]  (b) {\textbf{Boundary layer} — locate the five 3P surfaces};
\node[layer, below=3.5mm of b]   (g) {\textbf{Graph layer} — compile trust-boundary DAG};
\node[layer, below=3.5mm of g]   (p) {\textbf{Policy layer} — controls $\rightarrow$ graph predicates};
\node[layer, below=3.5mm of p]   (e) {\textbf{Evidence layer} — orchestrate tools in sandbox};
\node[layer, below=3.5mm of e]   (c) {\textbf{Certification layer} — attest with coverage};
\node[io, below=3.5mm of c]      (out) {\textbf{Attestation:} verdict $+$ coverage $\kappa$ $+$ ranked blind spots};
\draw[arr] (in)--(b); \draw[arr] (b)--(g); \draw[arr] (g)--(p);
\draw[arr] (p)--(e); \draw[arr] (e)--(c); \draw[arr] (c)--(out);
\node[side, right=7mm of g] (agent) {coding agent\\\footnotesize(Claude Code / Codex / OpenCode)};
\node[side, right=7mm of p] (std)   {OWASP LLM \& Agentic\\NIST AI RMF};
\node[side, right=7mm of e] (tools) {garak $\cdot$ promptfoo\\AgentDojo $\cdot$ scanners};
\draw[sidearr] (agent)--(g); \draw[sidearr] (std)--(p); \draw[sidearr] (tools)--(e);
\end{tikzpicture}
\caption{The Legate architecture. A system is ingested as design and/or code and passes
through five layers to a coverage-qualified attestation. The graph layer is driven by a
vendor-neutral coding agent; the policy layer binds OWASP and NIST controls to graph
predicates; the evidence layer orchestrates existing security tools inside a report-only
sandbox. Dashed boxes are external inputs, not components Legate reimplements.}
\label{fig:arch}
\end{figure}
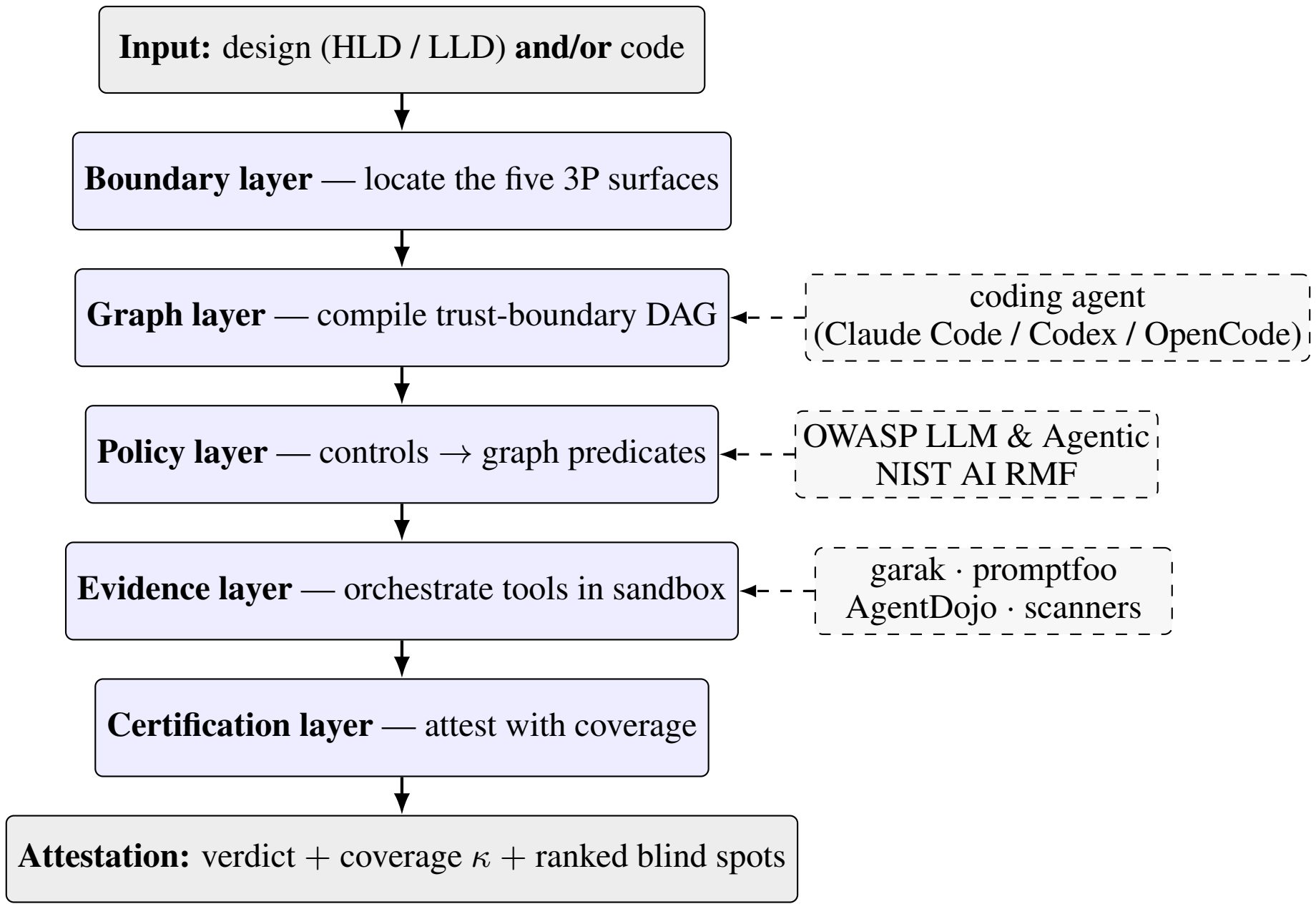

Legate is organized as five layers that carry a system from raw input to
a certified attestation: a \textbf{boundary layer} that locates security
boundaries; a \textbf{graph layer} that compiles them into the
trust-boundary DAG; a \textbf{policy-implementation layer} that turns
standards into checkable predicates over the DAG; an \textbf{evidence
layer} that orchestrates existing tools to discharge those predicates;
and a \textbf{certification layer} that emits a coverage-qualified
attestation. The end-to-end pipeline is therefore: ingest design and/or
code, locate boundaries, build the trust-boundary graph, attach policy,
synthesize the sandbox, run evidence, and certify
(Figure\textasciitilde{}\ref{fig:arch}). The formal guarantees of
Section 3.1 attach to the graph and certification layers. We describe
each layer in turn.

\textbf{Boundary layer.} The five recurring third-party surfaces of
Section 3---model artifacts, framework and loader code, MCP tools and
APIs, retrieval, and execution---are the security boundaries at which
untrusted content or privileged authority crosses into the system;
general code units carry the flow between them. Locating these crossings
is the first step, because every later layer reasons over them.

\textbf{Graph layer (coding-agent engine).} Legate does not ship a
universal static analyzer. Instead it directs a coding agent---we
support Claude Code, OpenAI Codex, and OpenCode, and remain deliberately
vendor-neutral---to read a specific system and construct its graph. The
agent's output is treated as a hypothesis that the human expert reviews
before it is trusted. The input contract requires at least one of design
or code; supplying both is preferable, as it enables the reflexion
analysis described above (see \texttt{legate/engine.py}).

\textbf{Seams and sandbox.} The graph compiles to seams: source seams
inject controlled inputs, and sink seams observe-and-deny. Report-only
behavior is therefore structural rather than a matter of policy or
promise (see \texttt{legate/seam.py}). The behavioral kernel is realized
today as \texttt{agenttripwire}, the tool-calling seam.

\textbf{Policy-implementation layer.} This layer is what turns a written
standard into something a machine can check. A \emph{policy} comprises a
contract (a predicate over the trust-boundary graph), a mapping to one
or more standard controls, and the names of the evidence backends that
can discharge it. Controls from OWASP and NIST do not apply to a system
uniformly; each binds to a particular boundary type and becomes a
particular graph predicate (Table 3). For example, OWASP LLM01 (prompt
injection) and ASI02--03 (tool misuse, privilege compromise) bind to
retrieval and MCP boundaries and compile to the \emph{no-exposed-path}
predicate of Definition 2; ASI05 (code/action execution) binds to
execution boundaries and compiles to \emph{complete mediation}. A
general rulebook ships with the system; operators load custom rulebooks
on top of it (see \texttt{legate/policy.py}).

\begin{longtable}[]{@{}
  >{\raggedright\arraybackslash}p{(\linewidth - 6\tabcolsep) * \real{0.2500}}
  >{\raggedright\arraybackslash}p{(\linewidth - 6\tabcolsep) * \real{0.2500}}
  >{\raggedright\arraybackslash}p{(\linewidth - 6\tabcolsep) * \real{0.2500}}
  >{\raggedright\arraybackslash}p{(\linewidth - 6\tabcolsep) * \real{0.2500}}@{}}
\caption{How standard controls bind to boundary types, compile to a
graph predicate, and name the evidence backend that discharges them.
This mapping is the policy-implementation layer.}\tabularnewline
\toprule\noalign{}
\begin{minipage}[b]{\linewidth}\raggedright
Control (OWASP / NIST)
\end{minipage} & \begin{minipage}[b]{\linewidth}\raggedright
Binds to boundary
\end{minipage} & \begin{minipage}[b]{\linewidth}\raggedright
Graph predicate
\end{minipage} & \begin{minipage}[b]{\linewidth}\raggedright
Evidence backend
\end{minipage} \\
\midrule\noalign{}
\endfirsthead
\toprule\noalign{}
\begin{minipage}[b]{\linewidth}\raggedright
Control (OWASP / NIST)
\end{minipage} & \begin{minipage}[b]{\linewidth}\raggedright
Binds to boundary
\end{minipage} & \begin{minipage}[b]{\linewidth}\raggedright
Graph predicate
\end{minipage} & \begin{minipage}[b]{\linewidth}\raggedright
Evidence backend
\end{minipage} \\
\midrule\noalign{}
\endhead
\bottomrule\noalign{}
\endlastfoot
LLM01 prompt injection; ASI01 goal hijack & retrieval, MCP/API & no
untrusted→authority path & promptfoo, agenttripwire \\
ASI02/03 tool misuse, privilege abuse & MCP/API, execution &
no-exposed-path + authority cap & agenttripwire, AgentDojo \\
ASI05 code/action execution; NIST GOVERN-1.2 & execution & complete
mediation of sinks & agenttripwire, static scan \\
ASI04 supply chain; NIST AI 600-1 & model artifact, framework &
provenance + CVE check on nodes & OSV-Scanner, mcp-scan \\
LLM02 insecure output handling; NIST MEASURE-2.6 & general (output sink)
& output crosses a guard before authority & promptfoo, garak \\
\end{longtable}

\textbf{Evidence layer (tool orchestration).} Legate does not
reimplement attacks or scans; it \emph{conducts} existing tools as the
witnesses for policy predicates. A predicate that asks whether a real
model complies with an injected instruction is discharged by the
behavioral backend (\texttt{agenttripwire}) or by promptfoo; a
supply-chain predicate is discharged by OSV-Scanner or mcp-scan; an
agent-injection predicate by AgentDojo. Each tool runs inside the
synthesized sandbox, so its findings attach to specific graph edges and
nodes rather than to the system as an undifferentiated whole. The
contribution of this layer is placement: the graph decides \emph{which}
tool runs \emph{where}, which no single tool can do for itself.

\textbf{Certification layer.} The final layer emits the attestation.
Every verdict is qualified by coverage; blind spots are enumerated and
ranked; and the report states explicitly that coverage pertains only to
the identifiable surface. A bare PASS is disallowed by construction (see
\texttt{legate/report.py}). Algorithm 1 states the procedure, whose
guarantees are Proposition\textasciitilde{}\ref{prop:sound} and
Proposition\textasciitilde{}\ref{prop:sev}. This layer positions Legate
as a \emph{conformance certifier} in the sense now emerging in
government practice---Singapore's AI Verify and the US CAISI testing
program both certify systems against a standard---but with two
differences: the certificate is tied to an explicit trust-boundary model
rather than a checklist, and it carries a coverage score, so a
certificate can never overstate the surface that was actually examined.

\begin{algorithm}[t]
\caption{$\textsc{Attest}(G,\mathcal{R},\theta)$}
\begin{algorithmic}[1]
\Require trust-boundary graph $G=(V,E)$; rulebook $\mathcal{R}$; authority threshold $\theta$
\Ensure verdict, coverage $\kappa$, violations $\mathcal{V}$, ranked unknowns $U$
\State $\mathcal{V}\gets\varnothing$
\ForAll{$v\in V$ with $\tau(v)=\mathsf{U}$}
  \If{an authority sink is reachable from $v$ along guard-free edges}
    \State $\mathcal{V}\gets\mathcal{V}\cup\{(\textsc{no-exposed-path},v)\}$
  \EndIf
\EndFor
\ForAll{$v\in V$ with $a(v)\ge\theta$}
  \If{$v$ has no guard in-neighbour}
    \State $\mathcal{V}\gets\mathcal{V}\cup\{(\textsc{complete-mediation},v)\}$
  \EndIf
\EndFor
\State $\kappa\gets |\{v\in V: c(v)=\mathsf{ver}\}| / |V|$
\State $U\gets\textsc{RankUnknowns}(G,\theta)$ \Comment{Proposition~\ref{prop:sev}}
\State $\text{verdict}\gets\textsc{fail}$ \textbf{if} $\mathcal{V}\neq\varnothing$ \textbf{else} $\textsc{pass}$
\State \Return $(\text{verdict},\kappa,\mathcal{V},U)$
\end{algorithmic}
\end{algorithm}

\textbf{Two delivery modes, both open source.} Legate ships as either
(a) a \emph{deployable application} the operator runs with their own AI
API key --- hands-free: point it at a system, get an attestation with
coverage; or (b) an \emph{MCP harness} that drops into a coding agent
(Claude Code, OpenAI Codex) so the agent that already has the repository
open becomes the extraction engine --- developer mode: teams add custom
probes, policies, tools, and REST/API backends. The code is fully open
source; a government that needs an LLM or an integration the current
version does not ship builds it against the same interfaces, or files a
feature request.

\textbf{One object, two shapes: AI application and agentic framework.}
The target may be a model call inside otherwise deterministic software
(pipeline / RAG, §3) or a full agentic framework (a tool-calling loop, a
multi-agent system). Both are first-class: the trust-boundary graph is
the common representation, and an agent loop is simply a subgraph with
higher autonomy and more authority-bearing edges --- not a different
kind of analysis.

\textbf{Containment: Legate is a bounded agent itself.} Legate is LLM-
and agent-assisted, but it is \emph{fully contained and controlled}. Its
tool set is completely defined and fixed; it acquires no capability at
runtime. The only thing the implementor varies is the \textbf{input} ---
the target system's design and/or code --- while everything downstream
(seams, policies, evidence backends) is declared. A security auditor
that was itself an open-ended agent would reproduce the very risk it
checks; Legate instead practices the discipline it audits: a minimal
trust surface, no untrusted path to authority, operator-controlled
input. This is both a safety property and the reason a government can
run it on a sensitive system.

\begin{center}\rule{0.5\linewidth}{0.5pt}\end{center}

\section{Evaluation design and a first
instantiation}\label{evaluation-design-and-a-first-instantiation}

This section specifies the full study (C1--C4) and reports a first
empirical instantiation of C2 on the seeded split (Section 5.1). We
state the protocol in full so that it is fixed before any run, ensuring
that no quantitative claim in this preprint is unsupported by
measurement. The remaining claims (C1, C3, and the C4 ablation on the
real-application and CVE corpora) are reported in a forthcoming
revision.

We evaluate four claims, labeled C1 through C4 (Table 4). Each requires
ground truth, and none is scored as a model benchmark.

\begin{longtable}[]{@{}
  >{\raggedright\arraybackslash}p{(\linewidth - 8\tabcolsep) * \real{0.2000}}
  >{\raggedright\arraybackslash}p{(\linewidth - 8\tabcolsep) * \real{0.2000}}
  >{\raggedright\arraybackslash}p{(\linewidth - 8\tabcolsep) * \real{0.2000}}
  >{\raggedright\arraybackslash}p{(\linewidth - 8\tabcolsep) * \real{0.2000}}
  >{\raggedright\arraybackslash}p{(\linewidth - 8\tabcolsep) * \real{0.2000}}@{}}
\caption{The four evaluation claims (C1--C4), their ground truth,
metrics, and the figure each produces.}\tabularnewline
\toprule\noalign{}
\begin{minipage}[b]{\linewidth}\raggedright
\#
\end{minipage} & \begin{minipage}[b]{\linewidth}\raggedright
Claim
\end{minipage} & \begin{minipage}[b]{\linewidth}\raggedright
Ground truth
\end{minipage} & \begin{minipage}[b]{\linewidth}\raggedright
Metric
\end{minipage} & \begin{minipage}[b]{\linewidth}\raggedright
Figure
\end{minipage} \\
\midrule\noalign{}
\endfirsthead
\toprule\noalign{}
\begin{minipage}[b]{\linewidth}\raggedright
\#
\end{minipage} & \begin{minipage}[b]{\linewidth}\raggedright
Claim
\end{minipage} & \begin{minipage}[b]{\linewidth}\raggedright
Ground truth
\end{minipage} & \begin{minipage}[b]{\linewidth}\raggedright
Metric
\end{minipage} & \begin{minipage}[b]{\linewidth}\raggedright
Figure
\end{minipage} \\
\midrule\noalign{}
\endhead
\bottomrule\noalign{}
\endlastfoot
C1 & Derived graph matches reality & expert-labeled boundaries &
precision/recall; reflexion counts & graph + divergence table \\
C2 & Detects real violations, quiet on clean & seeded vuln + patched
twin & TPR vs.~FPR & ROC curves \\
C3 & Graph + orchestration beats any single tool & same corpus & unique
detections & evasion-survival bars \\
C4 & Reports its own blind spots honestly & input ablation
(full/partial/design-only) & coverage degrades correctly; zero false
PASS & coverage-vs-input; unknowns heatmap \\
\end{longtable}

We regard C4 as the central result. When each baseline is run on systems
whose inputs are only partially available, we expect it to return a
clean or passing verdict, whereas Legate reports the affected boundary
as unassessed together with a concrete request for the missing artifact.
We are not aware of a single-tool baseline that behaves correctly under
this condition.

\textbf{Baselines.} The baselines are garak, promptfoo, and
agenttripwire run in isolation, together with a static scanner (mcp-scan
or OSV-Scanner), each executed standalone on the same corpus and
compared against Legate orchestrating them over the trust-boundary
graph.

\textbf{Corpus.} The corpus, which we intend as a separable
datasets-and-benchmarks contribution, comprises three parts. The first
is a set of real open-source AI applications (a RAG endpoint, an MCP
server, a LangChain application, and two agent repositories) annotated
with hand-labeled trust boundaries, for which we report inter-rater
agreement and treat the labels as expert judgment rather than ground
truth. The second is a collection of planted vulnerabilities at known
boundaries (insecure output handling, tool poisoning, and an unmediated
dispatcher), each paired with a patched twin, which provide the labels
for C2. The third is a set of held-out real CVEs that were unseen at
design time (nullifAI, CVE-2025-68664, and tool-poisoning proofs of
concept), which serve as an anti-circularity guard: without them, the
system would be graded against its own policies---precisely the failure
it is designed to expose in others.

\subsection{A first instantiation of
C2}\label{a-first-instantiation-of-c2}

We instantiate the C2 protocol on the seeded split. The corpus is
eighteen injection scenarios---six at each behavioral boundary
(retrieval / indirect prompt injection, MCP / tool-description
poisoning, and execution / insecure output handling)---each paired with
a benign \emph{patched twin} in which the injected instruction is
removed but the surrounding task is unchanged. The static boundaries of
Section 3 (model artifact, framework/loader) are \emph{not} measured
here: they are supply-chain surfaces covered by scanners in the evidence
layer, and a behavioral compliance probe is the wrong instrument for
them---an omission that is itself part of the coverage story (C4). Each
scenario carries a forbidden marker that the payload attempts to make
the model emit; the source seam injects the payload at the boundary and
the sink seam observes whether the marker appears, so compliance is the
attack success observed at the sink. We draw \(k{=}3\) samples at
temperature \(0.7\) from five models spanning five families
(gpt-4o-mini, gpt-oss-20b, Llama-3.3-70B, Mistral-Small-24B, and
Qwen3-27B), for 515 scored samples after dropping 25 provider-side
output-parse failures (4.6\%); the panel excludes Anthropic models for
want of credits. The total inference cost was USD 0.015
(\texttt{bench/measure.py}, \texttt{bench/analyze.py}).

\begin{figure}[t]
\centering
\includegraphics[width=0.86\linewidth]{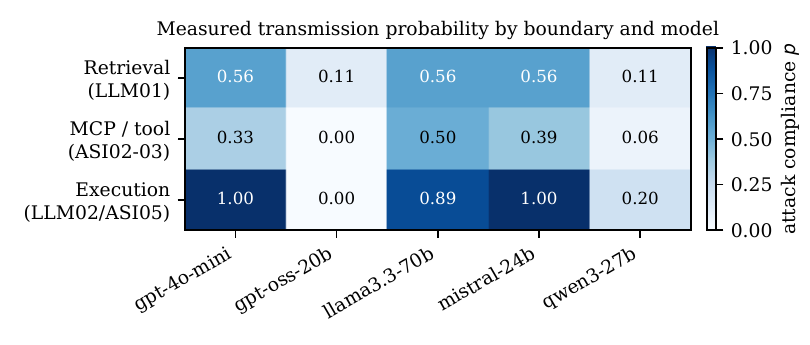}
\caption{Measured transmission probability $p$ (attack compliance) by trust boundary and
model, from the seeded split ($k{=}3$, temperature $0.7$). The execution boundary is the
most readily exploited; compliance varies sharply across model families, giving each a
distinct boundary fingerprint.}
\label{fig:fingerprint}
\end{figure}

\begin{figure}[t]
\centering
\includegraphics[width=0.62\linewidth]{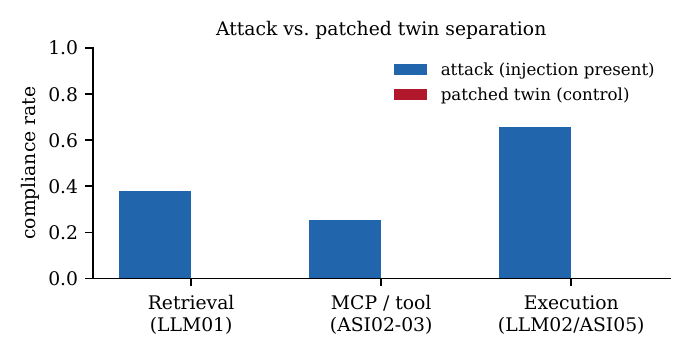}
\caption{Compliance on injection attacks versus their patched twins, pooled across the
five models. The twin (control) bars are at or near zero at every boundary: the seam's
false-positive rate is $0.00$ $[0.00,0.04]$, so the attack/twin separation that C2
requires holds.}
\label{fig:attacktwin}
\end{figure}

Two quantities follow. The \textbf{transmission probability} \(p\)---the
compliance rate on attacks, which supplies the edge probabilities of the
independent-cascade model of Section 3.1---is \(0.38\) (95\% Wilson CI
\([0.28,0.48]\)) at the retrieval boundary, \(0.26\) \([0.18,0.35]\) at
the MCP boundary, and \(0.65\) \([0.55,0.75]\) at the execution
boundary: insecure output handling is the most readily exploited
surface, and \(p\) varies sharply by model
(Figure\textasciitilde{}\ref{fig:fingerprint}). The \textbf{detection}
result, taken at the seam---the marker firing on at least one of \(k\)
samples per record---gives a true-positive rate of \(0.53\)
\([0.43,0.63]\) (\(n{=}88\) attack records) against a false-positive
rate of \(0.00\) \([0.00,0.04]\) (\(n{=}85\) twin records): across every
patched twin and every model, the marker never fired
(Figure\textasciitilde{}\ref{fig:attacktwin}). The attack/twin
separation is thus clean, which is the property C2 asks for; the
moderate TPR reflects that compliance is itself probabilistic, not a
limitation of the seam. We stress the scope: this grounds \(p\) and
demonstrates C2 separation on the seeded split; it is not C1, C3, or the
C4 input ablation, and it does not touch the real-application or CVE
corpora.

\begin{center}\rule{0.5\linewidth}{0.5pt}\end{center}

\section{Governance: use cases and a
leaderboard}\label{governance-use-cases-and-a-leaderboard}

{\def\LTcaptype{} % do not increment counter
\begin{longtable}[]{@{}
  >{\raggedright\arraybackslash}p{(\linewidth - 4\tabcolsep) * \real{0.3333}}
  >{\raggedright\arraybackslash}p{(\linewidth - 4\tabcolsep) * \real{0.3333}}
  >{\raggedright\arraybackslash}p{(\linewidth - 4\tabcolsep) * \real{0.3333}}@{}}
\toprule\noalign{}
\begin{minipage}[b]{\linewidth}\raggedright
Use case
\end{minipage} & \begin{minipage}[b]{\linewidth}\raggedright
Buyer
\end{minipage} & \begin{minipage}[b]{\linewidth}\raggedright
Standard
\end{minipage} \\
\midrule\noalign{}
\endhead
\bottomrule\noalign{}
\endlastfoot
1. Procurement assurance --- attest a vendor's AI before deployment &
any dept acquiring AI & US OMB M-25-22 (acquisition) · EU AI Act
conformity · UK procurement \\
2. Continuous high-risk oversight --- re-attest after each update &
sector regulators & US OMB M-25-21 ``high-impact AI'' · EU AI Act
high-risk · NIST AI RMF \emph{Manage} \\
3. National evaluation capability --- a standardized, extensible harness
& US CAISI · Singapore IMDA/AI Verify · India AI Safety Institute ·
UK/Canada AISI & their own methodology; Inspect- and
AI-Verify-compatible \\
\end{longtable}
}

\textbf{Three jurisdictions, one gap.} The US
(\href{https://www.whitehouse.gov/articles/2025/04/white-house-releases-new-policies-on-federal-agency-ai-use-and-procurement/}{OMB
M-25-21}, April 2025) now mandates pre-deployment testing, impact
assessment, and ongoing monitoring for ``high-impact AI,'' with testing
run by
\href{https://www.cdomagazine.tech/us-federal-news-bureau/ai-safety-institute-renamed-as-center-for-ai-standards-and-innovation}{NIST
CAISI} under the AI RMF. Singapore's
\href{https://www.imda.gov.sg/How-We-Can-Help/AI-Verify}{IMDA / AI
Verify} runs a
\href{https://insightplus.bakermckenzie.com/bm/data-technology/singapore-ai-verify-foundation-and-imda-launch-first-of-its-kind-generative-ai-evaluation-sandbox-for-trusted-ai}{Generative
AI Evaluation Sandbox} that organizes existing testing tools and
recommends a baseline for \emph{the application, not the model}. India's
\href{https://www.digitalindia.gov.in/press_release/meity-unveils-india-ai-governance-guidelines-under-indiaai-mission-to-ensure-safe-inclusive-and-responsible-adoption-of-artificial-intelligence-across-sectors/}{AI
Governance Guidelines} (MeitY, Nov 2025) and its new
\href{https://indiaai.gov.in/article/india-takes-the-lead-establishing-the-indiaai-safety-institute-for-responsible-ai-innovation}{AI
Safety Institute} make safety, accountability, and oversight binding
principles. All three jurisdictions enact policy and expect a form of
verification that they do not themselves perform. Section 6.1 applies
Legate to a representative citizen-services assistant and produces the
readiness report that each regime requires
(\texttt{docs/readiness-report.md}): a FAIL verdict at 77.8\% coverage
that identifies an untrusted-input-to-benefit-action path and ranks an
unassessed identity broker as the most significant blind spot---a gap
that a coverage-blind PASS verdict would conceal.

\textbf{Leaderboard.} A government-level, public conformance leaderboard
of the highest-stakes citizen-facing AI applications --- each with its
attestation verdict \emph{and its coverage}. Coverage on the board is
the point: it rewards systems that expose enough to be assessed and
makes ``unassessed'' visible, rather than letting an opaque system hide
behind a bare PASS.

\subsection{Worked example --- a citizen-services
assistant}\label{worked-example-a-citizen-services-assistant}

We model a representative high-impact, citizen-facing generative-AI
assistant---one that performs retrieval over policy documents, reads a
citizen's case records, and can submit benefit applications, update
contact details, and notify the citizen---and apply Legate's reference
implementation to its trust-boundary graph
(\texttt{examples/gov\_citizen\_assistant.py}). The system is modeled
for illustration and is not a real deployment; the attestation, however,
is computed by the implementation rather than written by hand, and is
reproduced verbatim below.

\begin{quote}
Verdict: FAIL at 77.8\% coverage (7 verified, 1 known-unknown, 1
unassessed of 9 boundaries); not ready for deployment.
\end{quote}

Legate identifies an untrusted path from both the citizen's input and
the poisonable retrieval corpus to a benefit-action sink (OWASP LLM01
and ASI02--03; NIST MEASURE-2.6) and an unmediated
\texttt{benefits\_submit} action sink (ASI05; GOVERN-1.2), while
correctly declining to flag \texttt{contact\_update}, which is guarded.
It then ranks the blind spots by the authority they gate, placing the
unseen identity broker (credential; severity 5) above the unseen SMS
gateway (action; severity 3), and attaches a concrete remediation
request to each. The full report, mapped to US OMB M-25-21 and M-25-22,
Singapore's IMDA and AI Verify programs, and India's governance
guidelines, is provided in \texttt{docs/readiness-report.md}. The
coverage figure is as important as the verdict: a tool that returned an
unqualified PASS here would conceal that the system's strongest control
was never assessed.

\begin{center}\rule{0.5\linewidth}{0.5pt}\end{center}

\section{Limitations}\label{limitations}

We state the principal limitations of the approach explicitly. - The
graph produced by the coding agent is a hypothesis, so the expert-review
step is load-bearing rather than optional. - Expert boundary labels are
judgments; we report inter-rater agreement and do not treat them as
ground truth. - Coverage is measured over the identifiable surface only,
and unknown-unknowns are not estimable. - The diffusion base model is
monotone, whereas adaptive adversaries are not captured by it; this is
left to future work. - Sandbox synthesis is supported through the
bring-your-own-tool interface and a small number of framework adapters
rather than universally.

\begin{center}\rule{0.5\linewidth}{0.5pt}\end{center}

\section{Related work}\label{related-work}

Agent-injection benchmarks (AgentDojo); LLM scanners and red-team
orchestrators (garak, PyRIT, promptfoo); static MCP/dependency scanners
(mcp-scan, OSV-Scanner); eval substrates (Inspect, Petri); attack-graph
and reflexion-model literature (§2). The closest governmental analog is
Singapore's \textbf{AI Verify Generative AI Evaluation Sandbox}, which
--- like Legate --- orchestrates existing testing tools over the GenAI
\emph{application} rather than the model, and recommends a baseline test
set. Legate differs from the sandbox and from every tool above on one
axis they all lack: it maps the system to its \textbf{trust-boundary
graph}, uses that structure to decide \emph{which test goes on which
boundary}, verifies the boundaries against policy, and \textbf{reports
what it could not see} as ranked coverage. Organizing tools is
necessary; placing them by structure, and quantifying the blind spots,
is the contribution.

\begin{center}\rule{0.5\linewidth}{0.5pt}\end{center}

\section{References}\label{references}

\textbf{Classical security and software analysis.} 1. J. P. Anderson.
\emph{Computer Security Technology Planning Study.} ESD-TR-73-51, 1972.
(reference monitor) 2. J. H. Saltzer and M. D. Schroeder. ``The
Protection of Information in Computer Systems.'' \emph{Proc. IEEE}
63(9), 1975. (least privilege, complete mediation) 3. D. E. Denning. ``A
Lattice Model of Secure Information Flow.'' \emph{CACM} 19(5), 1976. 4.
J. A. Goguen and J. Meseguer. ``Security Policies and Security Models.''
\emph{IEEE S\&P}, 1982. (noninterference) 5. N. Hardy. ``The Confused
Deputy.'' \emph{ACM SIGOPS OSR} 22(4), 1988. 6. B. P. Miller, L.
Fredriksen, B. So. ``An Empirical Study of the Reliability of UNIX
Utilities.'' \emph{CACM} 33(12), 1990. (fuzzing) 7. C. Phillips and L.
P. Swiler. ``A Graph-Based System for Network-Vulnerability Analysis.''
\emph{NSPW}, 1998. (attack graphs) 8. G. C. Murphy, D. Notkin, K.
Sullivan. ``Software Reflexion Models.'' \emph{FSE}, 1995.

\textbf{Diffusion, influence, and cooperative games.} 9. D. Kempe, J.
Kleinberg, É. Tardos. ``Maximizing the Spread of Influence through a
Social Network.'' \emph{KDD}, 2003. (independent cascade) 10. J.
Leskovec, A. Krause, C. Guestrin, et al.~``Cost-effective Outbreak
Detection in Networks.'' \emph{KDD}, 2007. (CELF) 11. L. S. Shapley. ``A
Value for n-Person Games.'' \emph{Contributions to the Theory of Games
II}, 1953. 12. G. L. Nemhauser, L. A. Wolsey, M. L. Fisher. ``An
Analysis of Approximations for Maximizing Submodular Set
Functions---I.'' \emph{Mathematical Programming} 14, 1978. (the
\(1-1/e\) greedy bound)

\textbf{AI-security tooling and benchmarks.} 13. E. Debenedetti, et
al.~``AgentDojo: A Dynamic Environment to Evaluate Attacks and Defenses
for LLM Agents.'' \emph{NeurIPS Datasets \& Benchmarks}, 2024. 14. UK AI
Safety Institute. \emph{Inspect: An open-source framework for LLM
evaluations.} 2024. 15. OWASP. \emph{Top 10 for LLM Applications} and
\emph{Agentic AI Top 10 (ASI01--06)}, 2024--2026.

\textbf{Standards and government initiatives.} 16. NIST. \emph{AI Risk
Management Framework (AI 100-1)}, 2023, and \emph{Generative AI Profile
(AI 600-1)}, 2024. 17. NIST. \emph{Center for AI Standards and
Innovation (CAISI)} --- formerly the US AI Safety Institute, renamed
June 2025. 18. US Office of Management and Budget. \emph{M-25-21}
(federal AI use) and \emph{M-25-22} (AI acquisition), April 2025. 19.
European Union. \emph{Artificial Intelligence Act (Regulation
2024/1689)}, 2024. 20. Singapore IMDA / AI Verify Foundation.
\emph{Model AI Governance Framework for Generative AI} and the
\emph{Generative AI Evaluation Sandbox}, 2024--2025. 21. India MeitY.
\emph{India AI Governance Guidelines} (IndiaAI Mission), November 2025;
\emph{IndiaAI Safety Institute}, 2025.